\documentclass[aps,prxquantum,reprint,superscriptaddress,longbibliography,nofootinbib,floatfix]{revtex4-2}
\usepackage{amsmath,amssymb,bm,graphicx,booktabs,braket}
\usepackage{newtxtext,newtxmath}
\usepackage{xcolor}
\usepackage[colorlinks=true,linkcolor=blue!50!black,citecolor=blue!50!black,urlcolor=blue!50!black]{hyperref}
\graphicspath{{figures/}}
\begin{document}
\title{Envelope-BP for delayed erasure decoding in high-rate quantum LDPC codes}
\author{Yuchen Guo}
\affiliation{State Key Laboratory of Low Dimensional Quantum Physics and Department of Physics, Tsinghua University, Beijing 100084, China}
\author{Weicheng Ye}
\affiliation{Department of Physics, The Chinese University of Hong Kong, Sha Tin, New Territories, Hong Kong, China}
\affiliation{FlipFlop Computing, Beijing 100085, China}
\author{Mu Qiao}
\affiliation{FlipFlop Computing, Beijing 100085, China}
\author{Shuo Yang}
\email{shuoyang@tsinghua.edu.cn}
\affiliation{State Key Laboratory of Low Dimensional Quantum Physics and Department of Physics, Tsinghua University, Beijing 100084, China}
\affiliation{Frontier Science Center for Quantum Information, Beijing 100084, China}
\affiliation{Hefei National Laboratory, Hefei 230088, China}
\author{Chen Zhao}
\email{chenzhao@eitech.edu.cn}
\affiliation{School of Mathematical Sciences, Eastern Institute of Technology, Ningbo, Zhejiang 315200, China}

\begin{abstract}
In neutral-atom quantum processors, the loss of an atom may be detected only at readout, after which the vacant site can be replenished with a fresh atom initialized in the zero state.
This delayed erasure reveals which atom was lost while leaving uncertain which gates it missed.
For each possible loss location, the recently proposed Pauli-envelope framework describes the effect of the missed gates through a set of joint detector and logical responses.
For rotated surface codes, this framework has yielded decoders that outperform earlier methods when atom loss dominates, but its extension to efficient decoding of general quantum low-density parity-check (qLDPC) codes has remained open.
Here we introduce Envelope-BP, a variant of belief propagation (BP) for jointly decoding delayed erasures and ordinary Pauli errors in high-rate qLDPC codes.
We augment the factor graph with nodes that encode mutually exclusive responses within a loss window or with constraints that enforce exactly one active candidate per window.
In circuit-level simulations of bivariate-bicycle codes using SWAP and Mid-SWAP schedules, retaining the full response distribution within each loss window reduces logical failure relative to independent reweighting across various loss rates.
In the pure-loss limit, Mid-SWAP circuits recover the full code distance. In mixed noise, our envelope decoder reduces the effective weight of atom loss by roughly $8.3\times$ relative to Pauli errors.
We further show that the same framework can use joint loss records to improve recovery under correlated two-atom loss.
These results make Envelope-BP a promising decoder for delayed erasures in high-rate qLDPC architectures based on neutral atoms.
\end{abstract}

\maketitle
\raggedbottom

\section{Introduction}\label{introduction}

Reconfigurable neutral-atom arrays support parallel entangling gates and arbitrary connectivity via atom transport \cite{transport2022,evered2023,logical2024,architecture2026}.
These capabilities enable key quantum error correction features, including transversal logical gates \cite{logical2024,architecture2026} and high-rate quantum low-density parity-check (qLDPC) codes \cite{breuckmann2021,tillich2014,panteleev2022,tanner2022,ref1,xu2024}, whose nonlocal checks substantially reduce physical-qubit overhead.
Realizing the full potential of these high-rate codes in neutral-atom architectures, however, requires overcoming atom loss alongside ordinary Pauli errors through efficient loss-aware decoding.

In neutral-atom circuits, atom loss occurs during Rydberg entangling gates \cite{evered2023,ref6,ref3}, atom transport \cite{manetsch2025}, or readout when residual Rydberg excitation prevents the optical tweezer from recapturing the atom \cite{ref3}.
Unlike ordinary Pauli errors, a lost atom removes all subsequent gates acting on it, altering the circuit structure itself \cite{ref2}.
The difficulty of decoding such losses depends critically on when the loss information becomes available.
When loss locations in space and time are identified immediately, such as via erasure conversion \cite{ref5,ma2023,scholl2023} or leakage-detection units \cite{chow2024}, they reduce to located erasures that admit tailored erasure decoders for both topological \cite{stace2009,delfosse2020} and qLDPC codes \cite{pecorari2025,gokduman2024,kuoouyang2024}.

In contrast, when frequent loss checks are unavailable or costly---for example, when loss is detected only at readout---detection reveals only a window of possible loss times, a setting known as \emph{delayed erasure}.
From the onset of loss until replenishment, the vacant site removes subsequent gates on that atom, so the decoder must infer the resulting missing-gate effects from the syndrome.
One approach to delayed erasure decoding maps each loss window onto independent reweighted error mechanisms. Examples include marginal-probability reweighting for matching decoders \cite{gu2025fault,gu2024optimizing} and averaged detector error models (DEMs) over candidate loss locations \cite{baranes2026}. These methods can be paired with loss-aware circuits and architectures \cite{architecture2026,sharma2026,yu2025locating} but omit the mutual exclusion between competing loss times.
Neural decoders have also been used to infer atom loss from syndrome histories while predicting logical outcomes \cite{wang2026loss} or to decode syndromes together with delayed loss records \cite{staples2026neural,liang2026streaming,chen2026ascend}.
More recently, the Pauli-envelope framework \cite{ref2} bounded missing-gate effects through sets of effective Pauli responses, enabling rotated-surface-code decoders that either enforce this mutual exclusion explicitly (Envelope-MLE) or capture it through more accurate edge reweighting (Envelope-Matching), achieving higher thresholds and effective loss distances.
However, extending such probability- and exclusion-aware decoding to general high-rate qLDPC codes remains open, as matching does not apply and exact maximum-likelihood decoding does not scale to large code blocks.

Belief propagation (BP) is well suited to the sparse checks of high-rate qLDPC codes, although short loops and stabilizer degeneracy can obstruct convergence \cite{kschischang2001,poulin2008}.
Ordered-statistics decoding (OSD) supplies a post-processing step when BP fails \cite{panteleev2021,roffe2020}, whereas Relay-BP improves the iterative search itself through disordered memory \cite{ref4}.
Applying these methods to delayed erasure requires an input model that retains the competing histories within a loss window and the probabilities of responses shared between them.

Here we introduce Envelope-BP to decode delayed erasures together with ordinary Pauli errors in qLDPC circuits.
We construct a probability distribution over Pauli-envelope responses by summing the contributions of loss locations that produce the same detector and logical pattern.
Envelope-BP encodes this distribution in the factor graph, either in one multistate variable per loss window or in a set of mutually exclusive multistate response groups.
We adapt SWAP and Mid-SWAP syndrome extraction to bivariate-bicycle (BB) codes to shorten the loss windows and reduce the number of possible locations the decoder must consider.
On the $[[72,12,6]]$ half-gross code and the $[[144,12,12]]$ gross code \cite{ref1}, both representations reduce logical failure relative to independent-reweighting baselines across various loss rates.
In particular, for the gross code at loss rate $q=0.001$, one Envelope-BP decoder (union-envelope) approaches the logical failure rate of Oracle, which receives the true loss locations.
In the pure-loss limit, the BB Mid-SWAP circuits exhibit effective loss distances comparable to the full code distance ($6.86$ for the half-gross code and $13.82$ for the gross code).
When ordinary Pauli errors and atom loss act together on the half-gross code, varying the loss fraction $\eta=2q/(p+2q)$ under union-envelope decoding reveals an effective noise scaling $p_{\rm eff}=p+2\kappa q$ with $\kappa=0.121$, so that atom loss ($2q$) contributes on average only $0.121$ times as much to the logical error rate as an equal Pauli error rate $p$.
Furthermore, we extend the description to correlated loss during entangling gates, motivated by experimental observations \cite{ref3} and Rydberg-gate modeling (Appendix~\ref{two-atom-loss-within-a-rydberg-entangling-gate}), and examine how the joint loss record helps locate loss events.

\section{Delayed erasure and its Pauli response}\label{delayed-loss-and-its-pauli-response}

\subsection{From syndrome extraction to belief propagation}\label{sec:bp-basics}

A qLDPC code is defined by a set of commuting stabilizer checks, where each check acts on a bounded number of qubits and each qubit participates in a bounded number of checks as the code size grows.
To measure a $Z$ check, an ancilla prepared in $\ket{0}$ receives a CNOT from each participating data qubit.
Measuring the ancilla in the $Z$ basis reads out their joint parity while preserving coherence within each parity sector in the ideal circuit.
For an $X$ check, an ancilla prepared in $\ket{+}$ controls the CNOTs and is measured in the $X$ basis.
One round of syndrome extraction measures the full set of checks.

\begin{figure*}[t]
\centering
\includegraphics[width=\textwidth]{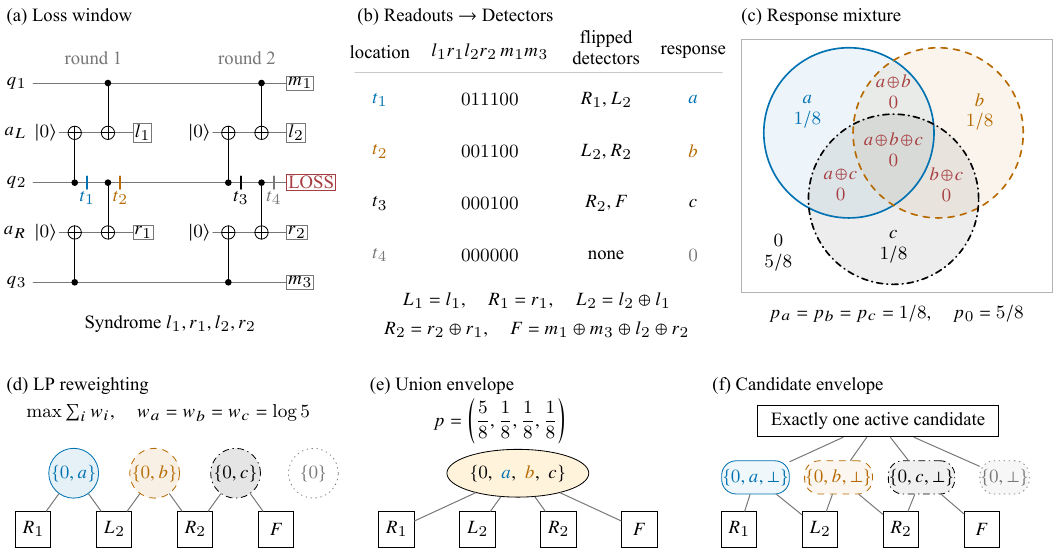}
\caption{From delayed erasure to BP decoding.
(a) Four candidate loss locations corresponding to the loss of $q_2$ detected at the end of the circuit.
(b) The readout and detector flips induced by different loss locations.
(c) Equal candidate weights and uniform response probabilities within each envelope.
(d) The LP reweighting baseline assigns an independent cost to each binary error variable connected to the detector nodes.
Independent activation allows the response $a\oplus b$ at additive cost.
Panels (e) and (f) show two Envelope-BP representations of the same response distribution.
(e) A window variable retaining complete responses.
(f) Candidate variables with exactly-one constraints. Here $\bot$ denotes an inactive candidate, while $0$ denotes an active candidate with zero response.
Colored nodes denote variable nodes, and white boxes denote factor nodes.}
\label{fig:1}
\end{figure*}

Different error mechanisms leave different signatures across repeated rounds.
An $X$ error on a data qubit between otherwise ideal rounds reverses the sign of every $Z$ check containing that qubit in all subsequent rounds, creating a domain wall in the time sequence of each affected check.
In contrast, a faulty ancilla readout changes only the recorded outcome in one round.
To identify these changes, we take the product of consecutive outcomes of the same check, or equivalently their sum modulo two in the binary convention of Fig.~\ref{fig:1}(b)~\cite{googleDetectors,bauschDetectors}.

In this circuit the initial boundary detectors are $L_1=l_1$ and $R_1=r_1$, while in the second round $L_2=l_1\oplus l_2$ and $R_2=r_1\oplus r_2$ compare each check with its previous outcome.
For each affected check, a persistent data error produces a single sign change at its onset, whereas an isolated readout error in an interior round produces two sign changes in adjacent time intervals.
These choices keep the relation between errors and detectors local in time.
More generally, a detector is a parity of measurement outcomes with a predictable fault-free value.
A deviation from that value is called a detection event.

In an ordinary DEM, a binary variable $e_i$ indicates whether error mechanism $i$ occurs.
Column $i$ of the detector matrix $H$ specifies which detectors it flips, and column $i$ of the logical matrix $L$ specifies which logical observables it flips.
We refer to these two flip patterns together as the detector and logical \emph{response} of error mechanism $i$. If error mechanism $i$ produces response $a$ when it occurs, then the binary variable $e_i$ indicates whether it contributes zero response ($e_i=0$) or $a$ ($e_i=1$).
The detector matrix defines a factor graph with one variable node per mechanism and one parity-check factor per detector, joined by an edge wherever $H_{ji}=1$.
Given the observed detector record $s$, the decoder seeks a likely assignment $e$ satisfying $He=s$ and uses $Le$ to predict the logical flips, with both products evaluated modulo two.

Sum-product BP estimates the probability that each mechanism occurred by exchanging messages along the edges of this graph \cite{kschischang2001,poulin2008}.
For example, a detection event at $j$ requires an odd number of neighboring mechanisms to have occurred.
If the incoming messages favor the absence of all but one mechanism, the message from $j$ to that mechanism favors its occurrence.
In the reverse direction, a variable combines its prior with the messages from its other detectors.
After each iteration, BP forms a tentative assignment from the estimated marginal probabilities and tests it against $He=s$.
An assignment that passes supplies a candidate correction.
Otherwise, the updates continue until the iteration budget is exhausted.
Appendix~\ref{independent-effective-costs} gives the update equations.

BP avoids enumerating exponentially many error configurations by updating one message in each direction along each edge per iteration.
For $M_0$ ordinary mechanisms that each flip $\bar d_0$ detectors on average, the graph has $m_0=M_0\bar d_0$ edges.
Reusing partial products among outgoing check messages gives $O(m_0)$ work per iteration.
Measuring $r$ stabilizer checks of mean weight $w$ requires $rw$ two-qubit gates per round in the circuits considered here.
Each gate supports a constant number of elementary Pauli faults, giving $O(rwR)$ such mechanisms over $R$ rounds and an ordinary edge count of order $O(rwR\bar d_0)$ for these fixed-depth schedules.
For the BB codes, $r$ scales with the number of data qubits $n$ and $w$ is constant.
In real experiments with noisy syndrome measurements, one commonly takes $R$ proportional to the code distance $d$ so that a chain of measurement faults spanning all rounds also has length of order $d$.

\subsection{Atom loss and the Pauli envelope}

The Pauli envelope provides an effective description of atom loss in a Clifford circuit \cite{ref2}.
For a given loss location, it specifies Pauli insertions in the original circuit that can cover all detector and logical responses the loss can produce.
To construct the envelope, we first consider the instant of loss.
When the atom carrying qubit $A$ is lost, the remaining register is left in the reduced state $\operatorname{Tr}_A\rho$, where $\rho$ is the joint state just before loss.
Averaging over the four Pauli operators on $A$ gives the same reduced state,
\begin{equation}
\frac14\sum_{P_A\in\{I,X,Y,Z\}}P_A\rho P_A
=\frac{I_A}{2}\otimes\operatorname{Tr}_A\rho.
\end{equation}
Therefore, Pauli insertions at the loss location account for the loss of quantum information.
Similarly, an insertion before readout allows either binary outcome for the missing atom.

The subsequent gates involving the absent atom are also missed.
To account for the missing gates, write the syndrome extraction circuit in terms of $H$, $S$, and CZ gates and represent the vacant site by a virtual qubit reset to $\ket{0}$ at onset.
An $S$ gate preserves this state, and a CZ gate with one input in $\ket{0}$ acts trivially on its partner.
An $H$ gate takes $\ket{0}$ to $\ket{+}$, so resetting the virtual qubit after each subsequent $H$ suffices to keep later CZ gates inactive.
As a result, the envelope allows any single-qubit Pauli after each subsequent $H$ gate on the lost atom.

In summary, the Pauli-envelope construction allows Pauli insertions on the lost atom at the loss location, after subsequent Hadamard gates, and before its final readout in an $H$/$S$/CZ expansion of the circuit \cite{ref2}.
In constructing the envelopes for the BB circuits, we cancel adjacent Hadamard gates on each qubit in this expansion before identifying the insertion locations.
Propagating each insertion through the circuit identifies which detectors and logical observables it flips.
Their binary sums give the joint response space for this loss location, denoted as $E$.

\subsection{Loss windows and probability distribution over envelopes}\label{herald-windows-in-a-replenished-quantum-memory}

A loss window extends from the last measurement confirming an atom's presence, or its most recent replenishment, to the readout that finds it absent.
Each intervening gate opportunity is a candidate loss location.
To shorten these windows, we adapt the SWAP and Mid-SWAP schedules to BB codes so that data and ancilla atoms exchange roles once per round (Appendix~\ref{numerical-decoding-and-final-correction}).
At the end of each round, the atoms serving as ancillas are measured and missing atoms are replaced before the next round.
Each atom thus returns to readout within two rounds, limiting how long a loss can go undetected.

An earlier loss leaves more gates unexecuted, so the same absence record can accompany different detector patterns [Fig.~\ref{fig:1}(a)].
For a loss location $t$, let $E_t$ denote the set of distinct joint detector and logical responses $x$ obtained by propagating the allowed Pauli insertions through the circuit. Errors with the same syndrome can have distinct responses if they flip different logical observables.
If a loss record $h$ leaves $T$ candidate locations, the allowed responses form the union
\begin{equation}
\mathcal U_h=\bigcup_{t=1}^{T}E_t.
\label{eq:envelope-union}
\end{equation}

For this fixed record, let $\pi_t$ be the probability that the loss occurred at location $t$. The response distribution is then
\begin{equation}
P(x)=\sum_{t=1}^{T}\pi_t P(x\mid t),
\qquad \sum_{t=1}^{T}\pi_t=1.
\end{equation}
In our independent-loss model, the candidate locations are equally likely, and the $N_t=|E_t|$ distinct responses within each envelope are equally likely.
A response shared by several envelopes receives a contribution from each corresponding location by
\begin{equation}
P(x)=\sum_{t:x\in E_t}\frac{1}{T N_t}.
\label{eq:envelope-mixture}
\end{equation}
Gate-dependent loss probabilities can be incorporated through nonuniform weights $\pi_t$.

We take the circuit shown in Fig.~\ref{fig:1}(a) as an illustrative example.
The absence of $q_2$ revealed at readout leaves four equally likely loss locations.
Each of the first three can produce either zero response or one of the linearly independent responses $a$, $b$, and $c$, respectively, with equal probabilities for zero and the corresponding nonzero response at each location, while the last location always gives zero response [Fig.~\ref{fig:1}(b)].
The four envelopes are thus $E_1=\{0,a\}$, $E_2=\{0,b\}$, $E_3=\{0,c\}$, and $E_4=\{0\}$.
Each nonzero response comes from a single location and has probability $(1/4)(1/2)=1/8$, since that location occurs with probability $1/4$ and produces its nonzero response with probability $1/2$. All four contribute to $P(0)=3(1/4)(1/2)+1/4=5/8$ [Fig.~\ref{fig:1}(c)].
In contrast, the combination $a\oplus b$ lies in the linear span of these responses but outside their union.
It has zero probability because $a$ and $b$ require different locations for the same loss.
A decoding representation must therefore account for both overlapping explanations and excluded combinations, as realized in our Envelope-BP constructions.

\section[Envelope-BP decoding]{Envelope-BP decoding}\label{incorporating-envelope-probabilities-into-belief-propagation}

The measured syndrome constrains the combined response of loss windows and ordinary circuit errors.
In Envelope-BP, we modify the factor graph to retain the probability of each shared response and enforce the exclusion between candidate loss locations.

\subsection[Factor-graph representations of Envelope-BP]{Factor-graph representations of Envelope-BP}\label{retaining-a-complete-herald-window}
To encode the exclusion between candidate explanations directly, we introduce two modified factor-graph constructions for BP decoding.
Union-envelope places the union of all envelopes associated with a loss window in a single large multistate node, with one state for each distinct response and prior probabilities given by Eq.~\eqref{eq:envelope-mixture} [Fig.~\ref{fig:1}(e)].
The variable connects to every detector affected by its responses.
Detector messages therefore update the probabilities of complete window responses, retaining both the exclusion between candidate explanations and the accumulated probability of responses shared by several candidates.

The joint distribution can also be expressed by a hidden candidate label \(t\) and a response \(x\in E_t\), with \(P(t,x)=\pi_t/N_t\) for \(x\in E_t\).
Summing over \(t\) gives the union-envelope probabilities, whereas the candidate-envelope graph retains this label through separate candidate variables and a constraint that exactly one candidate is active [Fig.~\ref{fig:1}(f)].
For an ordinary binary error mechanism, specifying that it occurred fixes its response. For atom loss, even specifying the location $t$ leaves a set of possible responses, the envelope $E_t$. In the candidate graph, the choice of active node specifies where the loss occurred, and the value of that node specifies which response in $E_t$ the loss produced. An active candidate can have zero detector and logical response, so its zero-response state must remain distinct from its inactive \(\bot\) state.

For candidate-envelope decoding, we further simplify the graph by collecting repeated joint detector and logical responses into disjoint groups.
Each distinct response appears in one group with its full weight from Eq.~\eqref{eq:envelope-mixture}.
For the four candidate nodes in Fig.~\ref{fig:1}(f), collecting identical responses leaves three groups $\{0,a,\bot\}$, $\{b,\bot\}$, and $\{c,\bot\}$.
The active zero state carries weight $5/8$ from all four loss locations, and the exactly-one constraint then sets the other two nodes to $\bot$.

The two Envelope-BP representations describe the same local prior after summing over candidate labels.
The difference lies in when this sum is performed.
Union-envelope performs it before exchanging syndrome messages, while candidate-envelope retains the location choice during message passing.
For example, in Fig.~\ref{fig:1}, the responses \(a\) and \(b\) both flip \(L_2\) and are mutually exclusive within the window.
In the candidate graph, their variables share both the \(L_2\) check and the exactly-one factor, forming a short loop through which evidence from \(L_2\) can return to the same check.
Because BP is an iterative approximation, these graphs can produce different beliefs and corrections at finite budget.
Their comparison tests how grouping the same loss uncertainty changes decoding.
\subsection{Computational complexity}
Now we discuss the computational complexity of message passing on the Envelope-BP factor graphs.
Union-envelope adds one multistate node per observed loss window, while candidate-envelope distributes its responses among mutually exclusive groups.
For a multistate node $g$ with $S_g$ states and $d_g$ neighboring factors, each state update uses $d_g$ incoming messages and each outgoing message sums over $S_g$ states.
The Envelope-BP updates therefore take $O(m_{\rm loss})$ work per iteration in addition to the $O(m_0)$ work on ordinary binary mechanisms. Here $m_{\rm loss}=\sum_g S_g d_g$, where $g$ runs over the multistate nodes associated with the observed loss windows $\mathcal H$.
For a window $h$, let $r_h$ be the rank of the span of its candidate envelopes $\{E_t\}$ in the joint detector and logical frame, and let $\bar d_h$ be the average number of detectors flipped by a basis direction of this span.
Suppose an atom participates in $O(w)$ gates per round and the window spans $R_h$ rounds.
Then there are $O(wR_h)$ candidate loss locations and at most $O(wR_h)$ Pauli insertion sites following each onset, giving a single-envelope rank $u=O(wR_h)$ and the loose span bound $r_h=O((wR_h)^2)$.
For union-envelope, $S_g=|\mathcal U_h|\leq 2^{r_h}$, since the node contains the distinct responses in the union of the candidate envelopes. Each adjacent detector must be flipped by at least one basis direction, so $d_g\leq r_h\bar d_h$. This gives
\begin{equation*}
m_{\rm loss}^{\rm union}=\sum_{h\in\mathcal H}|\mathcal U_h|d_h
\leq\sum_{h\in\mathcal H}2^{r_h}r_h\bar d_h ,
\end{equation*}
where $d_h$ is the number of detectors adjacent to window $h$.
For candidate-envelope, each group draws its active states from a single envelope of rank $u=O(wR_h)$, giving at most $2^u$ active states and one inactive state, and touching $O(wR_h\bar d_h)$ detectors and one exactly-one factor.

Across an experiment, a marginal loss rate $q$ per gate produces $O(qrwR)$ observed loss windows on average.
Because $w=O(1)$ for qLDPC codes, keeping the window length $R_h=O(1)$ via SWAP or Mid-SWAP schedules ensures that $r_h$, $u$, and the number of response states per window remain bounded as the code grows, so the per-iteration cost scales linearly with the ordinary graph size $m_0=O(rwR\bar d_0)$ at fixed $q$.
For comparison, representing each loss window instead by independent binary basis directions adds $m_{\rm loss}^{\rm bin}=\sum_{h\in\mathcal H}r_h\bar d_h=O(qrwR\times w^2R_h^2\times\bar d_h)$ binary edges and takes $O(m_0+m_{\rm loss}^{\rm bin})$ work per iteration. For each window, binary reweighting processes only the $r_h$ basis directions, whereas both Envelope-BP representations process all distinct responses, whose number can grow exponentially with the envelope rank, leading to a much larger constant factor per iteration.
Both approaches therefore share the same asymptotic scaling with code size for bounded windows, but differ in iteration time, as shown in Appendix~\ref{app:bp-timing}.

\subsection[Limitations of independent reweighting]{Limitations of independent reweighting}\label{independent-representations}

Although representing each loss window by independently selectable binary mechanisms avoids enumerating multistate responses, it fundamentally cannot enforce the mutual exclusion between competing loss locations [Fig.~\ref{fig:1}(d)].
In an independent-reweighting model, each binary mechanism is assigned an independent probability $p_i$ and a log-likelihood weight $w_i=\log[(1-p_i)/p_i]$ \cite{ref4}, so the sum of the selected weights gives the relative cost of a response measured against selecting none.
However, spanning the candidate envelopes with independent mechanisms necessarily permits combinations lying outside their union $\mathcal U_h$. In the example of Fig.~\ref{fig:1}, mechanisms for $a$ and $b$ permit $a\oplus b$ at additive cost.
Reweighting can therefore only penalize forbidden combinations through higher weights rather than excluding them.
To quantify this limitation in our benchmarks, we construct two independent-reweighting baselines aimed at matching the costs of allowed responses to their prior probabilities while making responses outside $\mathcal U_h$ as costly as possible.

The probability-fit construction uses the mixture in Eq.~\eqref{eq:envelope-mixture}, including all contributions from overlapping envelopes.
We choose linearly independent basis responses $b_i$ for the span of $\mathcal U_h$ and call them response directions.
Writing $u_i(x)\in\{0,1\}$ for the coordinates of $x$, the independent model assigns relative cost $C_w(x)=\sum_i w_i u_i(x)$.
Linear programming (LP) fits this cost to $\log[P(0)/P(x)]$ by minimizing the probability-weighted absolute deviation,
\begin{equation}
\begin{aligned}
\mathcal L_*={}&\min_{w_i}\mathcal L(w),\\
\mathcal L(w)={}&\sum_{x\in\mathcal U_h}P(x)
\left|C_w(x)-\log\frac{P(0)}{P(x)}\right|.
\end{aligned}
\label{eq:lp-primary}
\end{equation}
Among weights attaining this minimum, a second optimization raises the uniform mean cost over the full spanned space,
\begin{equation}
\begin{aligned}
\max_w\quad &\sum_iw_i,\\
\text{subject to}\quad &\mathcal L(w)=\mathcal L_*.
\end{aligned}
\label{eq:lp-secondary}
\end{equation}
This preserves the fit to allowed responses while penalizing combinations of directions from different envelopes that lie outside \(\mathcal U_h\), as illustrated in Fig.~\ref{fig:1}(d).
Appendix~\ref{independent-effective-costs} specifies the conversion from weights to independent priors.
In our numerical experiments, we regularize the fit by restricting each weight to the interval $0\leq w_i\leq W_{\max}$.

Reference-space (RS) reweighting instead uses envelope geometry to choose the weights.
We choose a candidate space $E_t$ of maximum rank and assign zero weight to its basis directions. We then extend this basis to span $\mathcal U_h$ and assign a finite positive weight to each added direction.
This favors responses within the reference envelope and provides a geometric approximation to the mixture probabilities.

Both constructions produce independent binary models for a standard BP decoder.
Their weights penalize combinations of responses from incompatible loss locations, approximating but never strictly enforcing the exclusion between candidate explanations.

\section{Numerical results under independent atom loss}\label{quantum-memories-with-independent-atom-loss}
\begin{figure*}[t]
\centering
\includegraphics[width=\dimexpr\textwidth*2/3\relax]{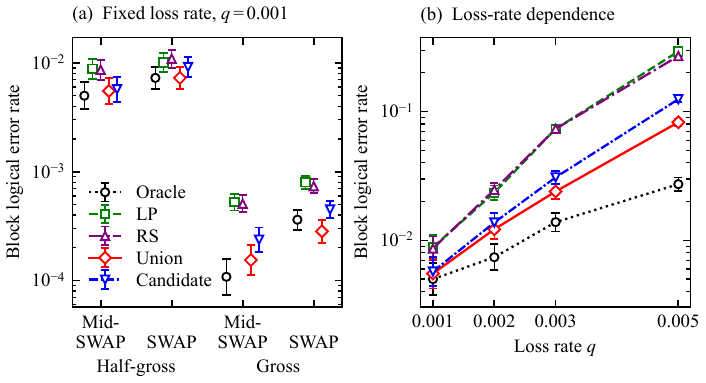}
\caption{Initial-budget decoding at $p=0.003$.
(a) Block logical error rate at $q=0.001$ for the SWAP and Mid-SWAP schedules of the half-gross and gross codes.
(b) Block logical error rate at different loss rates for the Mid-SWAP schedule of the half-gross code.
The half-gross code uses six syndrome-extraction rounds and 9,600 trials per point, and the gross code uses twelve rounds and 240,000 trials.
Error bars are 95\% Wilson intervals.}
\label{fig:2}
\end{figure*}

\subsection{Circuit-level setting}\label{circuit-level-setting}

We study the $[[72,12,6]]$ half-gross code and the $[[144,12,12]]$ gross code \cite{ref1} with six and twelve syndrome-extraction rounds, respectively.
Both stabilizer types are measured using the seven-layer interleaved CNOT schedule of Bravyi et al. \cite{ref1}, with initialization and final readout in the logical $Z$ basis.
We compare SWAP, which exchanges data and ancilla roles at the end of each round \cite{suchara2015swap}, and Mid-SWAP, which exchanges them after each check's first CNOT \cite{ref2}.
The BB implementations are described in Appendix~\ref{numerical-decoding-and-final-correction}.
The block logical error rate is the fraction of trials in which at least one of the twelve evaluated logical $Z$ observables is incorrect or no legal correction is returned.

We first consider the case where losses at the two ends of a gate are independent.
In the decoder comparisons of Secs.~\ref{logical-failure-at-fixed-loss-rate} and~\ref{increasing-the-physical-loss-rate}, the ordinary Pauli-noise parameter is fixed at \(p=0.003\) and sets the circuit's gate, preparation, measurement, and specified idle noise. In Sec.~\ref{pure-loss-ambiguity}, we vary $p$ and $q$ jointly, including the pure-loss limit $p=0$.
The loss parameter \(q\) is the marginal loss rate per atom per entangling-gate opportunity.
Detected vacancies are replenished at the next reset after imaging.

Because Envelope-BP is defined at the level of the factor graph, it can be paired with different iterative BP backends depending on the target regime (Appendix~\ref{independent-effective-costs}).
In the cross-decoder comparisons of Secs.~\ref{logical-failure-at-fixed-loss-rate}, \ref{increasing-the-physical-loss-rate}, and~\ref{gate-local-correlated-loss}, all methods receive the same sampled circuit outcomes and loss records and share the same sum-product BP backend with disordered-memory Relay updates \cite{ref4} and bounded OSD fallback (with exactly-one checks where required).
Oracle additionally receives the actual loss history and uses the corresponding conditional DEM within the same Relay framework, providing a reference with resolved loss locations.
The initial Relay budget consists of an 80-iteration stage followed by up to 301 stages of at most 60 iterations each, stopping when twenty stages have produced legal candidates.
For the high-statistics mixed-noise scaling scans down to $s=0.001$ in Sec.~\ref{pure-loss-ambiguity}, we instead pair the same union-envelope factor graph with an accelerated locally pruned Envelope-BP variant (Appendix~\ref{independent-effective-costs}).

\subsection{Logical failure at fixed loss rate}\label{logical-failure-at-fixed-loss-rate}

\begin{figure*}[t]
\centering
\includegraphics[width=\dimexpr\textwidth*2/3\relax]{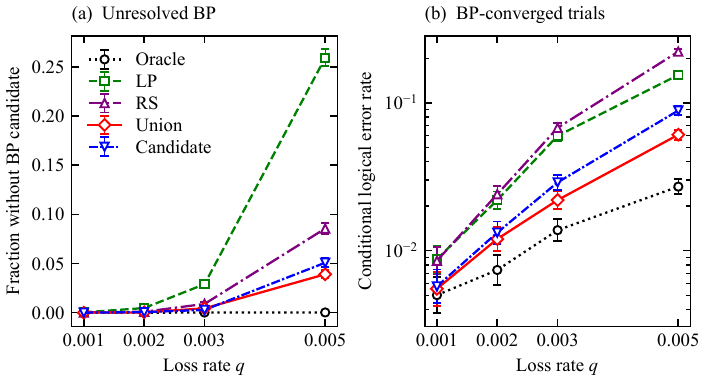}
\caption{Decoding results for the half-gross code under Mid-SWAP.
(a) Fraction of trials without a legal BP candidate.
(b) Block logical error rate among trials with a legal BP candidate.}
\label{fig:loss-rate-convergence}
\end{figure*}
At fixed loss rate, the union representation of Envelope-BP reduces logical failure relative to both reweighting baselines in both codes [Fig.~\ref{fig:2}(a)].
Despite knowing only a window of possible loss locations, union-envelope has a failure probability only slightly larger than that of Oracle for the half-gross code at \(q=0.001\).
Candidate-envelope also gives fewer failed blocks than either independent representation for both codes and schedules.
The small gap suggests that the loss record and syndrome together often constrain the logical effect of the loss sufficiently for recovery, even when several onset locations remain plausible.
For the larger gross code, the failure probability is about 1.4 times that of Oracle under Mid-SWAP, a gap whose origin lies partly in nonconvergence, as discussed below.

LP and RS perform similarly, even though RS is a heuristic assignment that does not optimize the probability fit used by LP.
Both have higher logical failure than union-envelope, with a larger relative gap in the gross code.
They assign weights to independently selectable error mechanisms, so the decoder can still combine responses from different envelopes even when no single loss location could produce that combination.
Reweighting changes how strongly these extra combinations compete with the allowed responses, but does not exclude them.

The Envelope-BP comparison isolates the effect of retaining or summing over the loss-location label.
Union-envelope combines explanations of a shared response before using syndrome messages.
It therefore retains their exclusion without requiring BP to resolve the additional candidate choices.
In contrast, candidate-envelope splits one loss window into several variables joined by an exactly-one constraint.
When candidates affect common detector checks, the separate variables and their exclusion constraint can introduce short loops through those checks.
Messages returning around a loop can carry information already used in an earlier update, so the resulting beliefs need only approximate the marginals~\cite{kschischang2001,poulin2008}.
Their performance difference shows that finite-budget decoding depends on how the same local mixture is represented in the factor graph.

SWAP and Mid-SWAP give broadly similar decoder rankings across schedules, with somewhat higher observed block logical error rates for SWAP [Fig.~\ref{fig:2}(a)].
Mid-SWAP exchanges roles by symmetry, whereas SWAP requires a measurement-conditioned Pauli-frame update.
We therefore use Mid-SWAP for the remaining benchmarks.

\begin{figure*}[t]
\centering
\includegraphics[width=\textwidth]{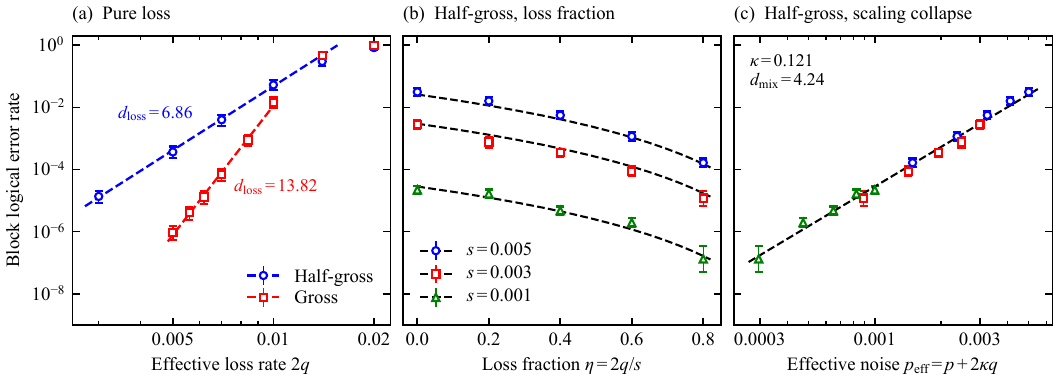}
\caption{Block logical error rate in the BB Mid-SWAP circuits.
(a) Fixed affine particular-solution error under pure loss, with power-law fits $P_{\rm L}\propto (2q)^{d_{\rm loss}}$ using the four lowest loss rates for the half-gross code and the six lowest for the gross code.
(b) Half-gross code block logical error rate under union-envelope decoding versus loss fraction $\eta=2q/s$ at fixed total noise strength $s=p+2q$. The three dashed curves show a single joint fit $P_{\rm L}=C p_{\rm eff}^{d_{\rm mix}}$ with $p_{\rm eff}=p+2\kappa q$ (sharing $C$, $\kappa$, and $d_{\rm mix}$ across all 15 points) evaluated at each $s$.
(c) The same 15 points and joint fit from (b) replotted against the fitted effective noise strength $p_{\rm eff}$, showing scaling collapse onto a single power-law curve.}
\label{fig:pure-loss}
\end{figure*}
\subsection{Increasing the physical loss rate}\label{increasing-the-physical-loss-rate}

We then vary the physical loss rate to obtain a comprehensive comparison between different decoders.
Logical failure increases with the physical loss rate for every decoder, while union-envelope remains the most accurate loss-informed representation across the measured range [Fig.~\ref{fig:2}(b)].
Candidate-envelope also lies below both independent models throughout the scan.
LP and RS have similar block logical error rates across the scan.

As $q$ increases, the block logical error rate of each loss-informed decoder grows further above that of Oracle [Fig.~\ref{fig:2}(b)].
Logical failure depends on both the response model and the ability of finite-budget BP to find a legal candidate.
A block can fail after BP finds a legal candidate or after BP finds none and the fallback search is invoked.
We characterize these two groups in Fig.~\ref{fig:loss-rate-convergence} through the fraction of trials without a legal BP candidate and the failure rate among converged trials.
With $q$ increasing from $0.001$ to $0.005$, all four loss-informed decoders show an increase in both quantities.
For union- and candidate-envelope, failures on BP-nonconverged trials account for roughly one third of the increase in the overall block logical error rate.

On unresolved trials, a larger search budget can uncover a legal BP candidate and thereby improve logical recovery.
Each extension restarts from the same physical input and acts only on trials without a legal BP candidate at the end of the preceding complete procedure.
For the half-gross code at the higher loss rate, a gap to Oracle persists even after the extensions, consistent with residual uncertainty about the loss locations.
For the gross code at $q=0.001$, both Envelope-BP failure rates decrease, and union-envelope narrows the gap to Oracle (Fig.~\ref{fig:3} in Appendix~\ref{independent-effective-costs}).
This proximity to Oracle in the larger memory provides evidence for the scalability of union-envelope decoding from the half-gross code to the gross code at this loss rate.

The BP-converged trials further help distinguish the quality of the error representation from the difficulty of finding a legal candidate.
For the half-gross code, union-envelope has the lowest conditional logical failure among the loss-informed methods at all three budgets, followed by candidate-envelope, with both below LP and RS (Fig.~\ref{fig:converged} in Appendix~\ref{independent-effective-costs}).
This ordering supports retaining mutual exclusion explicitly within BP rather than approximating it only through independent weights.

\subsection{Effective loss distance and mixed-noise scaling}\label{pure-loss-ambiguity}

Having compared decoders at fixed Pauli noise, we next characterize the intrinsic loss tolerance of the BB Mid-SWAP circuits and quantify how much less damaging delayed erasure is than ordinary Pauli errors under union-envelope decoding. For independent Pauli errors with probability $p$, the logical error rate scales asymptotically as $P_{\rm L}\propto p^{\lceil d_{\rm circ}/2\rceil}$, where $d_{\rm circ}$ is the circuit-level distance. By comparison, a loss record supplies spatial information about which atoms were lost, implying a larger effective distance. For the rotated surface code, Mid-SWAP extraction with Envelope-MLE recovers the full code distance $d_{\rm loss}=d$ in the pure-loss limit~\cite{ref2}. Here we examine the general scaling $P_{\rm L}\propto p_{\rm eff}^{d_{\rm eff}}$ for BB codes in both the pure-loss and mixed-noise regimes, asking (a) how rapidly the block logical error rate falls with loss rate in the pure-loss limit, and (b) how atom loss $q$ contributes to the effective noise strength $p_{\rm eff}$ when ordinary Pauli errors are also present.

We first consider the pure-loss limit ($p=0$), where we take $p_{\rm eff}=2q$ since $q$ is the marginal probability that a given qubit is lost after an entangling gate. When independent atom loss is the only source of noise, the observed loss windows contain all possible error locations. To probe the intrinsic loss distance of the circuit independently of finite-budget BP convergence, we take the affine span of each observed window's allowed joint detector and logical responses and use binary elimination to test whether two assignments can reproduce the measured syndrome while differing on a logical observable. Figure~\ref{fig:pure-loss}(a) shows the probability that a fixed particular solution of these affine equations gives the wrong logical response. Fitting $P_{\rm L}(q)\propto (2q)^{d_{\rm loss}}$ at low loss rates yields effective exponents of $6.86$ and $13.82$ for the half-gross and gross codes, respectively, comparable to their code distances of $6$ and $12$. As Staples \textit{et al.}~\cite{staples2026neural} suggest for the walking gross code, the effective exponent can exceed the code distance at finite noise rates when logical operators of nonminimal weight dominate the failures. Even when the syndrome leaves the exact loss times unresolved, the remaining explanations therefore typically agree on the logical response. For this agreement to break down, the observed windows must jointly support a logical-response change that leaves every detector unchanged, a condition that becomes rarer more rapidly in the gross code as the loss rate decreases.
\begin{figure}[t]
\centering
\includegraphics[width=\columnwidth]{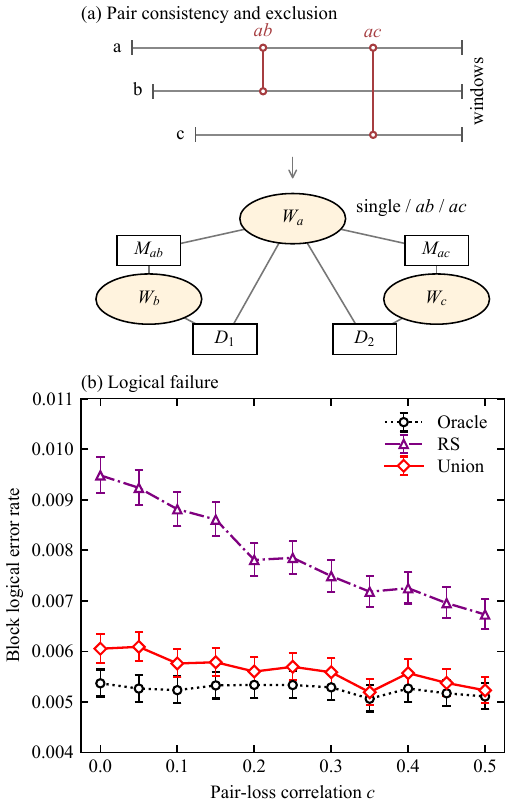}
\caption{Correlated-loss decoding.
(a) Three loss windows admit pair-loss explanations at shared gates $ab$ and $ac$.
Pair-consistency factors link the corresponding window variables, while detector factors impose syndrome parity.
Selecting $ab$ at $W_a$ excludes $ac$.
(b) Half-gross code block logical error rate after two extensions at $p=0.003$, $q=0.001$, with 288,000 trials per point.
At $c=0$ the decoders use their independent-loss versions.}
\label{fig:4}
\end{figure}

In the presence of both atom loss and ordinary Pauli errors, we evaluate union-envelope decoding on the half-gross code at three total noise strengths $s=p+2q$ as the loss fraction $\eta=2q/s$ varies [Fig.~\ref{fig:pure-loss}(b)]. Reaching the $10^{-7}$--$10^{-6}$ error-rate regime at $s=0.001$ requires up to $3\times 10^7$ trials per point, so these mixed-noise scans use the accelerated Envelope-BP variant on the same union-envelope factor graph. Its implementation and agreement with the full Relay-BP backend are detailed in Appendix~\ref{independent-effective-costs}. At fixed $s$, increasing $\eta$ lowers the block logical error rate by orders of magnitude. To quantify the relative cost of loss and Pauli errors in the mixed-noise regime ($\eta<1$), we model the effective noise strength as $p_{\rm eff}=p+2\kappa q$, where $\kappa$ measures the relative weight of atom loss compared with ordinary Pauli faults. An increment $2\Delta q$ in the loss contribution has the same effect on the block logical error rate as an increment $2\kappa\Delta q$ in the Pauli rate. A joint binomial fit $P_{\rm L}=C p_{\rm eff}^{d_{\rm mix}}$ to the 15 mixed-noise points yields $\kappa=0.121$ and an effective mixed-noise exponent $d_{\rm mix}=4.24$ over this finite noise range (above the asymptotic Pauli exponent $\lceil d/2\rceil=3$ and below the pure-loss exponent $d_{\rm loss}$). With these fitted parameters, the rescaled data across all three total noise strengths collapse onto a single power-law curve [Fig.~\ref{fig:pure-loss}(c)], validating the effective-noise description. Equivalently, an increase in the Pauli rate corresponds to an approximately $1/\kappa\simeq 8.3$ times larger increase in the loss contribution $2q$. The small value of $\kappa$ reflects the spatial information carried by the loss record, which identifies the missing atom. Union-envelope exploits this information to restrict the allowed circuit responses when inferring the logical correction.

\section{Correlated loss under an entangling gate}\label{gate-local-correlated-loss}

\subsection{Extending envelope decoding to correlated loss}\label{a-joint-loss-event-contains-location-information}

The preceding results assume that losses on the two atoms of an entangling gate occur independently. In practice, Rydberg entangling gates can also cause both participating atoms to be lost, as observed in gate-resolved measurements \cite{ref3}.
One possible mechanism is that decay during the interaction releases blockade and leaves the partner in a state registered as loss (Appendix~\ref{two-atom-loss-within-a-rydberg-entangling-gate}).
Loss-graph decoders already exploit such correlations for surface codes with teleportation-based loss-detection units \cite{perrin2026}.
For the gross code, Murri \cite{murri2026mixture} used shared gates to pair lost atoms and averaged detector error models over maximum matchings of the resulting loss graph.
Here we include pair events at shared gates alongside the single-atom histories of BB codes.
We vary a gate-local correlation parameter $c$ at fixed marginal loss opportunity $q$.
Conditional on both atoms being present at a gate, the sampled distribution satisfies
\begin{equation}
P(L_A)=P(L_B)=q,
\qquad P(L_A,L_B)=cq+(1-c)q^2.
\end{equation}
The value \(c=0\) gives independent loss.

We extend the union representation of Envelope-BP to correlated loss using single-window events and pair events at gates shared by two loss windows.
A single event has the envelope-mixture distribution defined above, while a pair event has the joint response space generated by loss at the shared gate on both atoms, including zero and one-sided responses.
Let \(z_e\in\{0,1\}\) indicate whether event \(e\) occurs, and let \(\partial e\) denote the one or two windows it explains.
A complete physical explanation thus satisfies
\begin{equation}
\sum_{e:\,a\in\partial e}z_e=1
\quad\text{for every observed window }a.
\label{eq:correlated-cover}
\end{equation}

Meanwhile, we assign each event a dimensionless activity $\lambda_e$ to weight the competing single and pair explanations.
For a single event in window $a$ with $T_a$ candidate locations and a pair event at a shared gate, respectively, we use
\begin{equation}
\lambda_a=1-(1-q)^{T_a},
\qquad \lambda_{ab}=cq.
\label{eq:event-activities}
\end{equation}
These activities approximate event likelihoods using the marginal window-loss probability and the common pair-loss contribution.
We retain the coverage constraint explicitly in union-envelope and approximate its consequences through independent weights in RS.

Union-envelope retains the event and response weights in its node states.
A single-event state in window $a$ has weight $\lambda_a P_a(x)$, where $P_a(x)$ is the mixture in Eq.~\eqref{eq:envelope-mixture} for window $a$.
A pair event covering $\partial e=\{a,b\}$ assigns equal conditional probability $1/|E_e|$ to each joint response.
Its state weight is therefore $\lambda_{ab}/|E_e|$, whose negative logarithm is split equally between the endpoints.
Each window selects one single-event or pair-event response, excluding other explanations that use it.
For each possible pair $ab$, a factor $M_{ab}$ links the endpoints and requires
\begin{equation}
\ell_{ab}(W_a)=\ell_{ab}(W_b),
\label{eq:pair-consistency}
\end{equation}
where $\ell_{ab}$ is the pair event and response label when selected, and an inactive label otherwise.
Together with the state weights, these factors preserve the mutual exclusion of event explanations and their response probability distribution, as shown in Fig.~\ref{fig:4}(a).

For comparison, we consider how independent reweighting can use the same event information.
A probability-preserving extension of independent reweighting is difficult because single and pair events share response patterns.
At a fixed shared gate, the pair Pauli envelope is the direct product of the two endpoint Pauli envelopes.
Once event labels are removed, the independent model assigns a response a total additive weight regardless of whether it arose from single or pair loss.
The complete cover prior instead weights these explanations separately before adding their probabilities, which is particularly important when the pair-event scale $cq$ greatly exceeds the independent-event scale $q^2$.
Independent additive weights do not generally retain this structure.
Therefore, we do not pursue a probability-fit LP extension here.

RS has a different purpose, as it provides a geometric preference for plausible response spaces without fitting their probabilities exactly.
We extend this heuristic by ranking shared-gate events using the log activity ratio $\Delta_{ab}=\log[\lambda_{ab}/(\lambda_a\lambda_b)]$ and greedily selecting nonoverlapping reference pairs with $\Delta_{ab}>0$.
Directions within a selected pair's joint reference space have zero weight, while additional directions receive the original RS weight plus $\Delta_{ab}$.
Windows outside these pairs retain their single-window reference spaces and RS weights.
This gives a heuristic preference for probable pair events within a standard independent-mechanism decoder.

\subsection{Logical recovery with correlated loss}\label{matched-and-unmatched-descriptions}

Figure~\ref{fig:4}(b) compares the extended RS and union-envelope decoders with Oracle as $c$ varies, after two budget extensions.
Union-envelope retains lower logical failure than RS and reaches essentially the same observed accuracy as Oracle at $c=0.5$.
Linking the loss windows to a shared pair event therefore allows the decoder to recover much of the location information carried by correlated loss.

Moreover, logical failure decreases overall for both RS and union-envelope as correlation grows, while Oracle shows no clear dependence on correlation.
This decrease is consistent with the additional information that a shared gate provides about the loss locations.
Conditional on both atoms being present at a gate, the expected number lost is $2q$, which remains unchanged as $c$ increases, whereas the probability that the gate loses at least one atom is
\begin{equation}
p_{\mathrm{event}}=2q-\bigl[cq+(1-c)q^2\bigr].
\end{equation}
Increasing $c$ therefore concentrates the same mean local loss into fewer events involving both atoms.
Such an event can disturb both atoms and their subsequent gates, producing a joint response that may be difficult to correct.
On the other hand, pair loss can help to locate the loss event.
Together with the smaller number of separate loss events, this location information can improve recovery as the pair contribution grows, as observed for Pauli-envelope decoding for surface codes \cite{ref2}.

The analysis involves the competition between a pair loss at a shared gate and separate losses anywhere in the two windows.
For $T_aq,T_bq\ll1$, the two single-event activities give a combined weight $\lambda_a\lambda_b\simeq T_aT_bq^2$.
Equating this weight to the shared-gate activity $\lambda_{ab}=cq$ gives a local crossover at $c_*\sim T_aT_bq$.
In the six-round half-gross Mid-SWAP circuit considered here, most of the entangling gates are connected to two windows with $T_a=T_b=12$, and such a pair of windows shares a single gate, so a common origin fixes both onset locations.
At $q=0.001$, the crossover gives $c_*=0.14$, so a shared origin can compete with two separate losses even at modest correlation.

\section{Discussion}\label{discussion}

In this work, we have introduced Envelope-BP to decode delayed erasures alongside ordinary Pauli errors in high-rate qLDPC codes by encoding structured missing-gate uncertainty directly into the BP factor graph.
Across circuit-level simulations of two representative BB codes, our results demonstrate that delayed loss detection still captures substantial erasure-like advantages in high-rate architectures without requiring mid-circuit erasure conversion.
In particular, BB Mid-SWAP circuits recover full-distance scaling in the pure-loss limit [Fig.~\ref{fig:pure-loss}(a)], while union-envelope decoding in the mixed-noise regime reduces the effective error weight of delayed erasure by roughly $8.3\times$ relative to ordinary Pauli faults [Fig.~\ref{fig:pure-loss}(b,c)].
Moreover, when entangling gates induce correlated two-atom loss, incorporating joint loss records allows union-envelope decoding to exploit the spatial pattern of missing atoms across the register and approach Oracle accuracy as correlation increases [Fig.~\ref{fig:4}(b)].

From a modeling perspective, our results show that the standard DEM, which represents circuit noise as independent binary error mechanisms, is insufficient to accurately capture atom loss.
Independent-reweighting baselines map envelope priors onto a standard DEM-like binary graph, but additive weights penalize unphysical combinations drawn from incompatible loss times instead of excluding them.
By contrast, the Envelope-BP factor graph provides a more physically faithful error-model description for lossy circuits by encoding mutually exclusive window responses and their accumulated probabilities directly in the graph.
Comparing union-envelope and candidate-envelope further shows that how this non-DEM representation is organized strongly affects iterative inference. Splitting a window into separate candidate variables joined by an exactly-one factor introduces short loops through shared detector checks that degrade finite-budget message passing, whereas marginalizing over candidate locations within a single multistate window node preserves exact physical exclusion while reducing the burden on BP.
The same factor-graph principle extends naturally to pair-consistency constraints for correlated two-atom loss.

Turning Envelope-BP into a real-time decoder for large-scale computations introduces several practical engineering challenges.
In real-time decoding, the decoding graph must already be updated dynamically as adaptive circuits execute. Under delayed erasure, this dynamic compilation must simultaneously incorporate the loss-induced Pauli envelopes conditioned on live loss-detection outcomes, generating the corresponding multistate window variables and constraints in real time.
Meeting strict real-time decoding time budgets further requires minimizing both this dynamic graph-construction time and the decoding runtime per shot to keep pace with syndrome extraction.
Although bounded loss windows keep per-iteration complexity linear in the code size, enumerating multistate window responses introduces a larger constant-factor overhead and less regular message updates than binary BP (Appendix~\ref{app:bp-timing}).
While our optimized backend (Appendix~\ref{independent-effective-costs}) illustrates one step toward lowering inference latency without sacrificing scaling accuracy, designing faster decoders that accurately capture atom loss and run efficiently on GPUs and FPGAs remains an important open challenge \cite{chen2026stack}.
For long computations, these fast decoders must also operate in a sliding-window fashion \cite{skoric2023window,tan2023parallel}, committing completed loss windows as syndrome rounds arrive while propagating compact boundary messages for unresolved windows without prematurely fixing a loss onset or double-counting shared events.

Finally, our study highlights two important directions for future work: general loss-exposing circuit design and fault-tolerant logical operations.
In this work, we focus on BB codes, whose equal numbers of data qubits and check ancillas directly allow adapting the SWAP and Mid-SWAP role-exchange schedules developed for surface and toric codes \cite{suchara2015swap,ref2}. For more general qLDPC codes where data and ancilla counts or connectivities do not match, dedicated circuits for exposing and replenishing losses must be designed separately.
In parallel, the same Envelope-BP framework extends naturally to general fault-tolerant logical circuits, as code surgery poses a decoding problem similar to quantum memory. Transversal gates can also correlate errors across code blocks \cite{cain2024correlated,ref2}, where an envelope variable can encode the joint response of both blocks.
Nonetheless, characterizing the quantitative logical-level performance of Envelope-BP across full logical circuits requires further research.
Jointly advancing loss-exposing qLDPC circuits, real-time envelope graph generation, and probability-aware factor-graph decoders offers a promising path toward scalable fault-tolerant quantum computing in reconfigurable atom arrays.

\noindent\textit{Note added.} While preparing this manuscript, we learned of independent work on a related topic by P.~Liu \textit{et al.}~\cite{liuBeliefMatching}.
After completing our work, we also became aware of a closely related preprint by R.~Liu \textit{et al.}~\cite{liu2026practical}.

\begin{acknowledgments}
Y.G. and S.Y. acknowledge support from the National Natural Science Foundation of China (NSFC) (Grant Nos.~92676105, 12475022, and 125B2100) and the Quantum Science and Technology--National Science and Technology Major Project (Grant No.~2021ZD0302100).
C.Z. acknowledges support from a startup fund from Eastern Institute of Technology, Ningbo.
Part of the computational work for this research was supported by the High Performance Computing Center at Eastern Institute of Technology, Ningbo.
\end{acknowledgments}

\appendix

\section{Two-atom loss within a Rydberg entangling gate}\label{two-atom-loss-within-a-rydberg-entangling-gate}

\subsection{Single- and pair-loss probabilities}\label{why-a-one-atom-loss-rate-does-not-specify-the-gate-channel}

For a gate acting on atoms \(A\) and \(B\), define disjoint probabilities \(p_{00}\), \(p_{10}\), \(p_{01}\), and \(p_{11}\) for neither, only \(A\), only \(B\), or both atoms being classified as lost.
The marginal loss rates are \(q_A=p_{10}+p_{11}\) and \(q_B=p_{01}+p_{11}\), where independent loss gives \(p_{11}=q_Aq_B\).
Experiments also observe correlated loss during entangling gates \cite{ref3}, which requires the decoder to include pair events explicitly.

Loss is defined operationally by the detection sequence.
An absent-atom signal can indicate physical removal from a tweezer, but it can also result from population outside the qubit manifold that the detection sequence classifies as loss.
For example, residual Rydberg excitation contributes when the post-gate sequence converts it into a loss signal. The circuit description therefore depends on how the experiment classifies these outcomes.

\begin{figure*}[t]
\centering
\includegraphics[width=\textwidth]{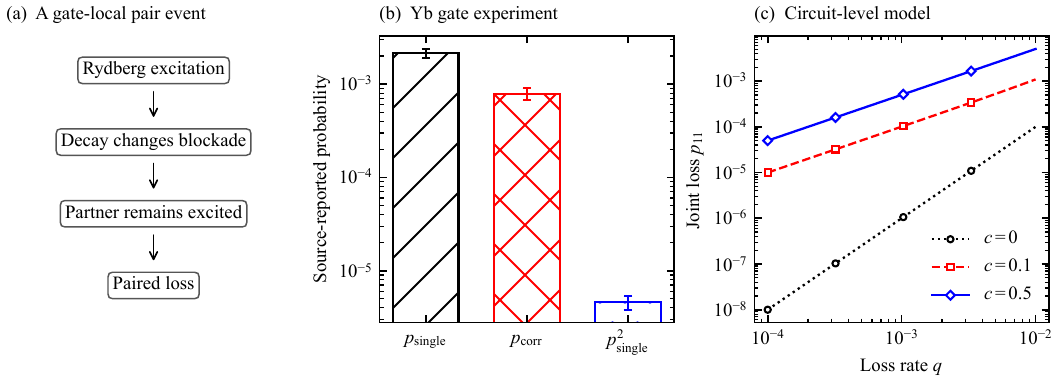}
\caption{Two-atom loss during a Rydberg gate.
(a) Decay can release blockade and leave the partner excited.
(b) Experimental single-loss ($p_{\rm single}$) and correlated-loss ($p_{\rm corr}$) parameters and reported uncertainties from Ref.~\cite{ref3}, Fig.~3d.
(c) Joint-loss scaling in the circuit model for several correlations.}
\label{fig:A1}
\end{figure*}

\subsection{Rydberg blockade and a loss-induced change of dynamics}\label{rydberg-blockade-and-a-loss-induced-change-of-dynamics}

We now discuss a possible physical mechanism for correlated loss during a Rydberg entangling gate, in which decay changes the blockade experienced by the partner atom.
A minimal driven model contains computational states \(|0\rangle\), \(|1\rangle\) and a Rydberg state \(|r\rangle\).
With \(n_j=|r\rangle_j\langle r|\), an effective two-atom Hamiltonian is \cite{saffman2010}

\begin{equation}
\begin{aligned}
\frac{H(t)}{\hbar}={}&\sum_{j=A,B}\left[\frac{\Omega_j(t)}{2}e^{i\phi_j(t)}|r\rangle_j\langle1|+\mathrm{h.c.}\right]\\
&-\sum_{j=A,B}\Delta_j(t)n_j+Vn_An_B.
\end{aligned}
\end{equation}
Here \(\Omega_j\), \(\phi_j\), and \(\Delta_j\) specify the drive, and \(V\) is the blockade interaction.
Decay into a level \(|\mu\rangle\) is described by a jump operator \(J_{j\mu}=\sqrt{\Gamma_{j\mu}}|\mu\rangle_j\langle r|\), and the density matrix obeys

\begin{equation}
\dot\rho=-i[H/\hbar,\rho]+\sum_{j,\mu}\left(J_{j\mu}\rho J_{j\mu}^{\dagger}-\tfrac12\{J_{j\mu}^{\dagger}J_{j\mu},\rho\}\right).
\end{equation}
Independent local jumps can therefore produce correlated loss outcomes because the atoms evolve under an interacting Hamiltonian before and after a jump.

A decay that removes blockade can leave the partner excited at the end of the pulse [Fig.~\ref{fig:A1}(a)].
When the detection sequence converts that residual excitation to loss, one initiating decay produces two loss signals.
If the initiating decay has small probability $\epsilon$, the joint-loss probability can scale as $\epsilon$ times the conditional probability of partner loss, making $p_{11}$ much larger than the product of the marginals.

We illustrate this mechanism by integrating the Lindblad equation for a phase-modulated CZ pulse.
The gate lasts $0.404\,\mu\mathrm{s}$, with $\Omega/2\pi=3\,\mathrm{MHz}$, Rydberg lifetime $46\,\mu\mathrm{s}$, and $V/\Omega=450/4.6$.
The decay branching fractions into $|0\rangle$ and $|1\rangle$ are each $0.035$, while the remaining decay can preserve or remove blockade.
We average over the four computational inputs and classify residual Rydberg population as loss at the end of the pulse.
The resulting probabilities per atom pair per gate are
\begin{center}
\begin{tabular}{ccc}
\toprule
Blockading fraction & Exactly one atom lost & Both atoms lost\\
\midrule
$0$ & $2.62\times10^{-3}$ & $6.53\times10^{-4}$\\
$1/3$ & $2.84\times10^{-3}$ & $4.36\times10^{-4}$\\
$0.366$ & $2.86\times10^{-3}$ & $4.15\times10^{-4}$\\
\bottomrule
\end{tabular}
\end{center}
Here the blockading fraction is the fraction of decay outside the computational manifold that retains blockade.
For the symmetric input average at zero blockading fraction, the marginal loss probability is $q_A=q_B=2.62\times10^{-3}/2+6.53\times10^{-4}=1.963\times10^{-3}$.
Independent loss with these marginals would give $q_Aq_B\simeq3.85\times10^{-6}$, whereas the simulated joint probability is $p_{11}=6.53\times10^{-4}$, about 170 times larger.
This excess establishes positive loss correlations in the input-averaged distribution.
Moreover, increasing the blockading fraction reduces the joint probability, supporting the mechanism in which decay releases blockade and allows the partner to remain excited until the loss readout.

\subsection{Experimentally resolved two-atom loss}\label{experimentally-resolved-two-atom-loss}

Senoo and collaborators measured loss during Rydberg entangling gates in \(^{171}\)Yb arrays and resolved a correlated component well above the expectation from the square of single-atom loss \cite{ref3}.
Their protocol ionizes residual Rydberg population after each CZ gate.
They discuss decay-induced interruption of blockade followed by partner excitation as an explanation of the joint signal. The reported per-CZ fit parameters are approximately \(p_{\rm single}=0.00214\) and \(p_{\rm corr}=0.000790\), as shown in Fig.~\ref{fig:A1}(b).
The experimental parameters describe the single-atom and two-atom loss scales represented in our model by the marginal rate $q$ and the joint probability $p_{11}=cq+(1-c)q^2$, respectively.

\subsection{Relation to the circuit-level pair-loss parameter}\label{relation-to-the-memory-correlation-parameter}

In the symmetric circuit model of the main text [Fig.~\ref{fig:A1}(c)], the disjoint outcomes are

\begin{equation}
\begin{aligned}
p_{11}&=cq+(1-c)q^2,\\
p_{10}=p_{01}&=(1-c)q(1-q),\\
p_{00}&=1-2q+p_{11}.
\end{aligned}
\end{equation}
For experimentally determined symmetric marginals \(q\) and a joint probability \(p_{11}\), the corresponding effective parameter would be

\begin{equation}
c=\frac{p_{11}-q^2}{q(1-q)}.
\end{equation}
The conditional probability of losing the partner given one loss is

\begin{equation}
P(L_B\mid L_A)=c+(1-c)q.
\end{equation}
At \(q=0.001\) and \(c=0.5\), this conditional probability is approximately one half, compared with \(0.001\) for independent loss.
Detecting two missing atoms can consequently provide strong evidence for loss at a shared gate.
In a delayed-detection circuit, that evidence restricts the intersection of two possible loss histories.

\section{Decoder details and convergence analysis}\label{independent-effective-costs}

\subsection{Binary BP updates}\label{app:binary-bp}

For independent binary mechanisms with occurrence probabilities $p_i$, conditioning on the detector record $s$ gives
\begin{equation}
 P(e\mid s)\ \propto\ {\bf 1}[He=s]\prod_i p_i^{e_i}(1-p_i)^{1-e_i},
\end{equation}
where the parity constraint is evaluated modulo two.
Write $\ell_i=\log[(1-p_i)/p_i]$ for the prior log odds in favor of $e_i=0$.
Let $\partial i$ denote the detectors adjacent to variable $i$ and $\partial a$ the variables adjacent to detector $a$.
Initialize the variable-to-detector messages to $u_{i\to a}=\ell_i$.
In each iteration, detector $a$ sends
\begin{equation}
 v_{a\to i}=2\,\operatorname{atanh}\!\left[
 (-1)^{s_a}\prod_{j\in\partial a\setminus\{i\}}\tanh(u_{j\to a}/2)\right],
\end{equation}
and variable $i$ returns $u_{i\to a}=\ell_i+\sum_{b\in\partial i\setminus\{a\}}v_{b\to i}$.
The estimated posterior log odds of variable $i$ include all its neighbors, $\ell_i+\sum_{b\in\partial i}v_{b\to i}$.
A negative value favors an error at $i$.
The resulting binary decisions are tested against $He=s$ after each iteration.
These are the ordinary sum-product updates. The Relay-BP backend used in the cross-decoder comparisons modifies the variable updates with disordered memory \cite{ref4}.

\subsection{Independent weights}

The independent models use basis responses $b_i$ with binary coordinates $u_i(x)$ and additive relative cost $\sum_i w_i u_i(x)$, as defined in Sec.~\ref{independent-representations}.
The independent mechanism probabilities are $p_i=(1+e^{w_i})^{-1}$.

Equations~\eqref{eq:lp-primary} and \eqref{eq:lp-secondary} define the two LP objectives.
Each binary coordinate is one for half the responses in the full spanned space, giving a uniform mean cost of $\frac12\sum_i w_i$.
Maximizing this mean among primary optima discourages small weights on combinations outside the candidate union.
RS uses a reference candidate space with zero weights and a fixed weight on additional directions.
Both models retain the ordinary nonloss mechanisms and their logical responses.

The correlated reference-cover RS model chooses nonoverlapping, prior-favored pair reference spaces.
Unpaired windows use single-window reference spaces.
Weights on the remaining directions depend on the RS weight scale and the pair-prior benefit.

\subsection[Decoding budget and BP convergence]{Decoding budget and BP convergence}\label{decoding-budget-and-unresolved-loss-histories}

\begin{figure*}[t]
\centering
\includegraphics[width=\textwidth]{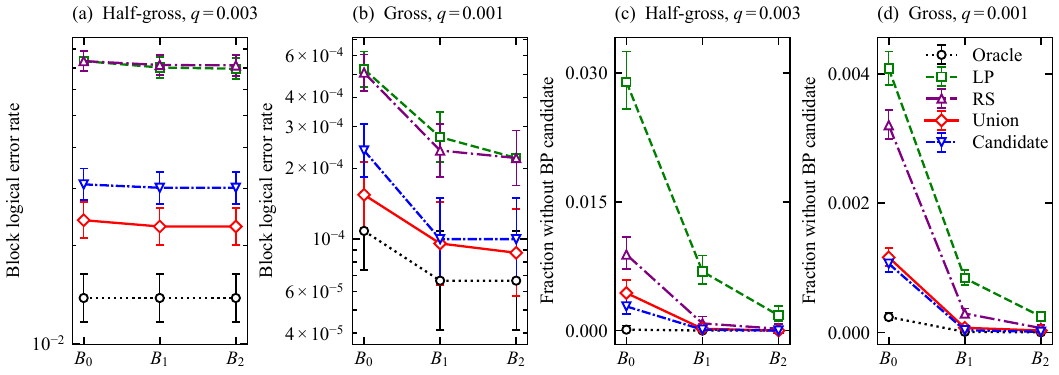}
\caption{Budget dependence of (a,b) block logical error rate and (c,d) BP nonconvergence for the half-gross code at $q=0.003$ and the gross code at $q=0.001$.
Budgets $B_0=301\times60$, $B_1=1000\times200$, and $B_2=5000\times200$ specify Relay stages and iterations per stage.
Each extension acts on previously nonconvergent trials.}
\label{fig:3}
\end{figure*}

Figure~\ref{fig:3} compares logical recovery and convergence at the initial budget $B_0$ and the two extensions $B_1$ and $B_2$.
We increase the budget to $1000\times200$ and then $5000\times200$, where each pair gives the maximum number of Relay stages and iterations per stage.
At $q=0.001$, union-envelope approaches Oracle for the gross code after the extensions.
This proximity to Oracle in the larger memory provides evidence for the scalability of union-envelope decoding from the half-gross code to the gross code at this loss rate.

\subsection[Logical failure conditioned on BP convergence]{ Logical failure conditioned on BP convergence}\label{resolving-candidate-labels-inside-a-window}

\begin{figure}[t]
\centering
\includegraphics[width=\columnwidth]{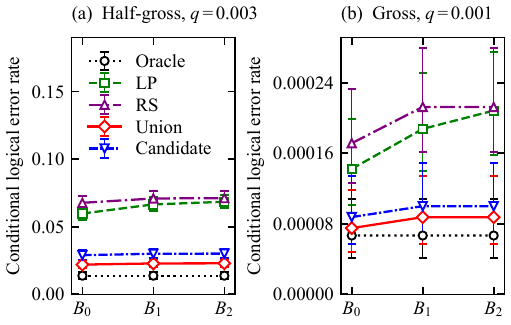}
\caption{Failure conditioned on BP convergence for (a) the half-gross code at $q=0.003$ and (b) the gross code at $q=0.001$.
Each point is conditioned on its own BP-converged subset, which changes with budget.}
\label{fig:converged}
\end{figure}

The conditional failure probability in Fig.~\ref{fig:converged} separates logical errors in the BP-converged subset from errors following nonconvergence.
In both memories, union-envelope remains below candidate-envelope, which in turn remains below LP and RS at all three budgets.
These conditional rates support preserving the envelope alternatives within BP, while the full-cohort results show that successful convergence is also essential to realizing that advantage.

\subsection{Accelerated Envelope-BP variant for low-error-rate scaling}\label{app:accelerated-envelope-bp}

To collect up to $3\times 10^7$ trials per point in the half-gross mixed-noise scans of Fig.~\ref{fig:pure-loss}(b,c), we pair the same union-envelope factor graph with a lightweight, locally pruned Envelope-BP backend rather than running full-graph Relay-BP on every trial.
For each shot with a nonzero syndrome or observed loss windows, ordinary binary fault columns are first restricted to a local neighborhood of the triggered detectors and observed loss windows, while all observed union-envelope window variables are retained.
We then run four parallel min-sum lanes for a short iteration budget.
If the initial narrow pass does not reach an unflagged consensus or exceeds a shot-adaptive cost threshold calibrated on unlabeled trials, the search expands to a wider neighborhood.
If the accelerated search still yields no legal candidate after restoring all ordinary fault columns, the decoder falls back to the initial stage of standard Relay-BP.

We verify consistency between this accelerated variant and the full Relay-BP backend across the mixed-noise parameter sweep.
On the nine half-gross points where full Relay-BP is computationally tractable ($s=0.005$ for $\eta\le 0.6$ and $s=0.003$ for $\eta\le 0.8$), replacing the accelerated results with full Relay-BP in the 15-point joint mixed-noise fit yields $\kappa=0.135$ and $d_{\rm mix}=4.28$, in close agreement with $\kappa=0.121$ and $d_{\rm mix}=4.24$ obtained from the accelerated variant alone.
Stratified audits against full Relay-BP at $s=0.001$ likewise show zero logical-sector discrepancies on all rescued trials and consistent logical failure rates, confirming that the scaling collapse and Pauli--loss equivalence factor reported in Fig.~\ref{fig:pure-loss}(b,c) are robust to the choice of Envelope-BP backend.

\begin{figure*}[t]
\centering
\includegraphics[width=\textwidth]{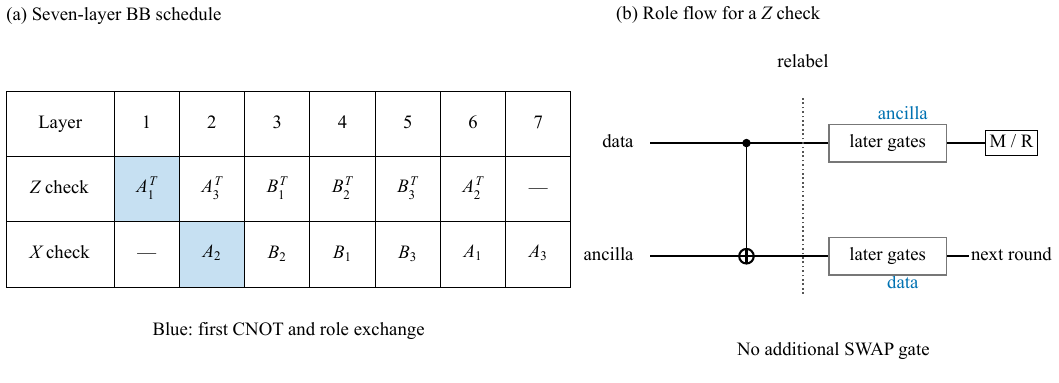}
\caption{BB Mid-SWAP schedule.
(a) Seven CNOT layers from Ref.~\cite{ref1}, Table~5, where blue cells mark the first gate of each check.
(b) A $Z$-check pair exchanges roles after its first CNOT.
M/R denotes measurement and reset.}
\label{fig:midswap}
\end{figure*}

\section{BB codes and syndrome extraction}\label{numerical-decoding-and-final-correction}

\subsection{Bivariate-bicycle codes}
A BB code is specified by commuting binary matrices $A$ and $B$ built from translations on an $l\times m$ periodic grid \cite{ref1}.
Let $S_l$ and $S_m$ be cyclic permutation matrices, and define $x=S_l\otimes I_m$ and $y=I_l\otimes S_m$.
The CSS check matrices are
\begin{equation}
H_X=[A\ B],\qquad H_Z=[B^T\ A^T],
\end{equation}
with $AB=BA$ ensuring $H_XH_Z^T=0$.
The two instances used here are
{\small\setlength{\arraycolsep}{3pt}
\begin{equation}
\begin{array}{c|c|c|c}
\text{code}&(l,m)&A&B\\\hline
\text{half-gross }[[72,12,6]]&(6,6)&x^3+y+y^2&y^3+x+x^2\\
\text{gross }[[144,12,12]]&(12,6)&x^3+y+y^2&y^3+x+x^2
\end{array},
\end{equation}
}%
where each monomial is a matching of the periodic grid.
We label the terms $A_1=x^3$, $A_2=y$, $A_3=y^2$ and $B_1=y^3$, $B_2=x$, $B_3=x^2$, following their order in the check construction.

\subsection{SWAP and Mid-SWAP}
Figure~\ref{fig:midswap} lists the seven CNOT layers of the Bravyi schedule \cite{ref1}.
Each monomial specifies a parallel matching between checks and data, with CNOT direction from data to ancilla for $Z$ checks and from ancilla to data for $X$ checks.

In the SWAP schedule, we reverse the final CNOT of each check and measure the qubit that entered the round as data.
For a $Z$ check, let $d$ and $a$ be the computational-basis labels of the data and ancilla just before this gate.
The reversed CNOT gives the same syndrome bit $s=d\oplus a$ on the measured qubit and leaves $a$ on the old ancilla.
A conditional $X$ frame update restores the data label $a\oplus s=d$ on the new data qubit.
An $X$ check uses the corresponding construction in the $X$ basis with a conditional $Z$ frame update.

For the Mid-SWAP schedule, role exchange uses the symmetry of the state after a check's first CNOT.
For a $Z$ check, the ancilla $a$ begins in $|0\rangle$, and an arbitrary data state $|\psi\rangle_d=\alpha|0\rangle+\beta|1\rangle$ gives
\begin{equation}
\operatorname{CNOT}_{d\to a}|\psi\rangle_d|0\rangle_a
=\alpha|00\rangle_{da}+\beta|11\rangle_{da}.
\end{equation}
The joint state is unchanged by exchanging $d$ and $a$.
By linearity, this property also holds when the data is entangled with the rest of the register.
For an $X$ check, the ancilla begins in $|+\rangle$ and the same symmetry holds in the $X$ basis.
The roles can therefore be exchanged after the first CNOT without applying a physical SWAP gate.

All subsequent gates act on the atoms assigned to the updated roles.
At the end of the round, the atom that entered as data is measured as an ancilla, while its partner carries the data into the next round.
Measurement reveals absence, and the next reset replenishes the vacant site, exposing losses within one or two rounds.

\section{\texorpdfstring{Cost of a BP iteration}{Cost of a BP iteration}}\label{app:bp-timing}

We measured one BP leg for each of the 9,600 half-gross Mid-SWAP trials at each loss rate on one NVIDIA A800 GPU.
Batches of eight trials ran for 60 iterations with the initial memory coefficient fixed at $\gamma_0=0.125$, and we recorded cumulative GPU time every ten iterations.
A linear fit to the six checkpoints gives the mean time per trial per iteration at this batch size.

\begin{figure}[t]
\centering
\includegraphics[width=\columnwidth]{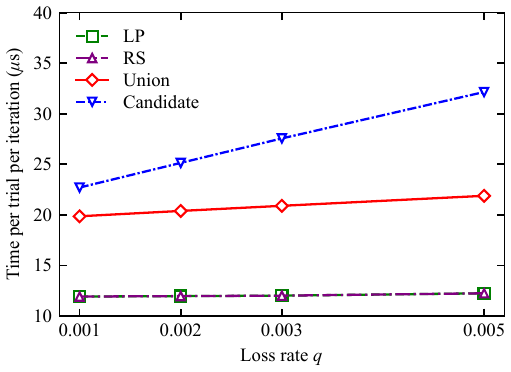}
\caption{Half-gross Mid-SWAP iteration time on one A800.}
\label{fig:iteration-time}
\end{figure}

LP and RS have nearly identical iteration times over the scan [Fig.~\ref{fig:iteration-time}].
The ordinary half-gross graph has 432 detector checks and 16,164 binary mechanisms with a mean of 5.64 detector incidences per mechanism, giving 91,116 edges in total. As $q$ increases from 0.001 to 0.005, the mean number of added loss edges rises from 0.17\% to 0.82\% of the ordinary edge count.
This small change in graph size helps explain the weak loss-rate dependence of both iteration times.
A union-envelope iteration takes 1.7 to 1.8 times as long as an LP iteration.
In candidate-envelope, partitioning the same responses can reduce the number of detectors touched by an individual group, but each group sends its own messages and participates in the window's exactly-one constraint.
On this GPU the candidate representation takes longer per iteration than the union representation, and the difference grows as more windows contain detected losses.

% \nocite{losspriorBibStyle}
% \bibliographystyle{apsrev4-2}
\bibliography{references}
\end{document}